\documentclass[aps,prl,reprint,amsmath,amssymb,superscriptaddress,floatfix]{revtex4-2}
\usepackage{graphicx}
\usepackage{bm}
\usepackage{xcolor}
\usepackage[colorlinks=true,linkcolor=blue!50!black,citecolor=blue!50!black,urlcolor=blue!50!black]{hyperref}

\newcommand{\dd}{\mathrm{d}}
\newcommand{\vS}{v_\Sigma}

\begin{document}

\title{Universal Information-Geometric Signatures of Approaching Bifurcations}

\author{Jiawen Chang}
\affiliation{Department of Physics, Hong Kong Baptist University,
Kowloon Tong, Hong Kong SAR, China}
\affiliation{Centre for Nonlinear Studies, Hong Kong Baptist University,
Kowloon Tong, Hong Kong SAR, China}

\author{Qianyuan Tang}
\email{tangqy@hkbu.edu.hk}
\affiliation{Department of Physics, Hong Kong Baptist University,
Kowloon Tong, Hong Kong SAR, China}

\author{Weikang Wang}
\email{wangwk@itp.ac.cn}
\affiliation{Institute of Theoretical Physics,
Chinese Academy of Sciences, Beijing 100190, China}
\affiliation{School of Physical Sciences, University of Chinese Academy of Sciences, Beijing 100049, China}

\date{\today}

\begin{abstract}
Critical slowing down signals an approaching bifurcation but does not identify its type. We show that under slow linear driving and weak noise, the covariance Fisher–Rao speed scales inversely with the time to bifurcation, with a universal prefactor determined by the softening exponent and the observable critical dimension. Time-delay embedding recovers hidden critical directions, while the drift of the mean and its associated softening distinguish saddle-node bifurcations from other real-mode instabilities. These geometric signatures enable the identification of impending bifurcations from scalar time series without prior knowledge of the threshold time, as demonstrated in stochastic normal forms and conductance-based neuron models.
\end{abstract}

\maketitle

The loss of stability is often preceded by growing fluctuations and a slower recovery from perturbations~\cite{wissel1984,wiesenfeld1985,tredicce2004}. These precursors have been used to anticipate transitions in ocean circulation, ecosystems, and neuronal activity~\cite{lenton2008,scheffer2009,izhikevich2007,dakos2008,boers2021,ditlevsen2023,carpenter2006,dakos2012,meisel2015}. They reveal a weakening of stability but need not distinguish the disappearance of an equilibrium from an exchange of stability or the onset of oscillations. The distinction matters because different instabilities call for different interventions~\cite{kuehn2011,kuehn2013,kefi2013,bonciolini2018}.

Bifurcation types can be inferred by fitting dynamical models~\cite{ditlevsen2023}, analyzing fluctuation spectra~\cite{bury2020}, training classifiers~\cite{bury2021}, or reconstructing Jacobians~\cite{lade2012,williamson2015,hobden2026}. We ask which features of the instability are encoded in the evolving fluctuation distribution. We use information geometry~\cite{amari2000}, which measures changes in probability distributions rather than fluctuation amplitudes. Rather than using Fisher information solely as an indicator of regime shifts~\cite{karunanithi2008,mayer2007}, we relate the rate of change of fluctuation distributions to the softening of critical modes. This relation explains which information survives partial observation.

\begin{figure*}[!t]
\includegraphics[width=\textwidth]{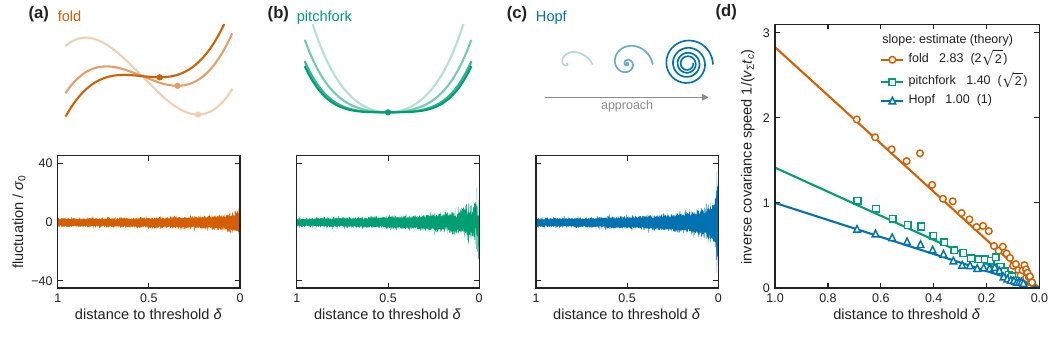}
\caption{Fluctuation geometry near three bifurcations. (a--c) Potentials for the fold and pitchfork and schematic phase-plane spirals for the Hopf at $\delta=1,0.4,0.1$ (light to dark). Dots mark the stable equilibria. The arrow indicates approach to threshold. Lower panels show noisy ramps ($\delta_0=1$, $v=10^{-5}$, $D=10^{-6}$) as fluctuations in units of $\sigma_0$ versus $\delta=1-t/t_c$, where $\sigma_0$ is the initial linear-noise standard deviation. The moving equilibrium is subtracted for the fold. Only one Hopf component is displayed. (d) Inverse covariance speed $1/(t_c\vS)$ versus $\delta$. Lines: Eq.~\eqref{eq:clock}. Symbols: local estimates from covariance-eigenvalue trends for fold (circles), pitchfork (squares) and Hopf (triangles, both components used). The legend gives global slope magnitudes with theoretical values in parentheses. The fits estimate $t_c$, whereas the axes use its true value to convert time into distance and normalize speed.}
\label{fig:1}
\end{figure*}

We consider a stochastic dynamical system driven toward a local bifurcation from its stable side. With additive noise, the state $\bm X$ obeys
\begin{equation*}
\dd\bm X=\bm f(\bm X,\delta(t))\,\dd t+\sqrt{2D}\,\dd\bm W_t,
\end{equation*}
where $\bm W_t$ is a standard multidimensional Wiener process and $D$ is a constant noise intensity. We impose a linear ramp $\delta(t)=\delta_0-vt=v(t_c-t)$, where $\delta$ is the distance to threshold, $v>0$ is the driving rate, and $t_c=\delta_0/v$ is the deterministic bifurcation time. The stable equilibrium $\bm X_*(\delta)$ satisfies $\bm f(\bm X_*,\delta)=0$. All eigenvalues of the Jacobian $J=\partial\bm f/\partial\bm X|_{\bm X_*}$ have negative real parts for $\delta>0$. We write the largest real part as $-\kappa$, with $\kappa>0$ the slowest decay rate.

As the threshold approaches, either a real eigenvalue or the real part of a complex-conjugate pair tends to zero. Let $E_c$ be the corresponding critical subspace of real dimension $r$, and $r_o=\operatorname{rank}(H|_{E_c})$ the number of critical directions seen by a fixed linear observation $H\bm X$. Linearizing the normal forms in Table~\ref{tab:1} gives $\kappa\propto\delta^\beta$, with different softening exponents $\beta$ or critical dimensions. Figure~\ref{fig:1}(a--c) illustrates these distinct mechanisms: a fold equilibrium approaches a saddle, the pitchfork potential flattens, and Hopf oscillations decay more slowly. The three noisy records nevertheless show the same qualitative growth of fluctuations.

In the weak-noise, slow-driving limit, a scalar linearized mode has a quasistationary Gaussian distribution with mean $\mu$ and variance $\sigma^2=D/\kappa$~\cite{gardiner2009}. The Fisher--Rao line element measures the local distinguishability of distributions~\cite{costa2015},
\begin{equation}
\label{eq:metric}
\dd s^2=\frac{(\dd\mu)^2}{\sigma^2}+\frac12(\dd\ln\sigma^2)^2
\equiv\dd s_\mu^2+\dd s_\Sigma^2.
\end{equation}
The speed $\dd s/\dd t$~\cite{ruppeiner1995,crooks2007,sivak2012,ito2020,nicholson2020} describes motion in the space of distributions, not along a trajectory. Its square separates into mean and covariance contributions. For the scalar mode the covariance speed is $\vS=\dd s_\Sigma/\dd t=|\dd\ln\kappa/\dd t|/\sqrt{2}$. Unlike the variance itself, it measures relative softening independently of $D$.

Each noise-excited critical direction with variance proportional to $\kappa^{-1}$ contributes equally to the leading squared covariance speed when covariance-axis motion is subleading~\cite{SM}. For observable critical modes sharing a decay rate, the linear ramp gives our central result,
\begin{equation}
\label{eq:clock}
\vS(t)(t_c-t)\simeq\beta\sqrt{\frac{r_o}{2}}.
\end{equation}
We denote the dimensionless prefactor on the right by $P$. Although relaxation slows, the distribution changes increasingly rapidly under the drive. Each halving of the remaining time adds the same statistical length, $P\ln2$. The length depends on the exponent and the observable dimension, not on the constant noise intensity or ramp rate.

\begin{table*}[!t]
\caption{Deterministic normal forms on the stable side ($\delta>0$) and their leading geometric signatures. The decay rate $\kappa$ and exponent $\beta$ follow from linearization. The dimensionless prefactor is $P=\beta\sqrt{r_o/2}$ [Eq.~\eqref{eq:clock}], with inverse-speed slope magnitude $1/P$. Here $q$ is real, $z$ complex and $\omega\ne0$. Parentheses denote scalar instantaneous observation of Hopf. Otherwise all critical directions are observed.}
\label{tab:1}
\begin{ruledtabular}
\begin{tabular}{lcccccc}
Bifurcation & Normal form & Stable state & $\kappa(\delta)$ & $\beta$ & $r_o$ & $1/P$ \\
\hline
Fold & $\dot q=\delta-q^2$ & $q^*=\sqrt{\delta}$ & $2\sqrt{\delta}$ & $1/2$ & $1$ & $2\sqrt{2}$ \\
Pitchfork & $\dot q=-\delta q-q^3$ & $q^*=0$ & $\delta$ & $1$ & $1$ & $\sqrt{2}$ \\
Hopf & $\dot z=(-\delta+i\omega)z-|z|^2z$ & $z^*=0$ & $\delta$ & $1$ & $2\ (1)$ & $1\ (\sqrt{2})$ \\
\end{tabular}
\end{ruledtabular}
\end{table*}

Equation~\eqref{eq:clock} predicts a linear decrease of the inverse speed as the threshold approaches. For the ramp with $\delta_0=1$, the normalized inverse speed is $\delta/P$. Estimates from the simulated records follow this prediction [Fig.~\ref{fig:1}(d)], using both components for Hopf. The fold differs from the pitchfork through its softening exponent, and the Hopf differs through the number of softening directions. The geometry distinguishes local stability structures that share the usual precursors.

\begin{figure}[!t]
\includegraphics[width=\columnwidth]{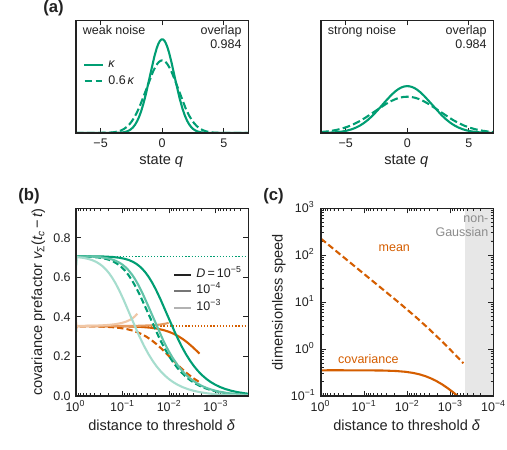}
\caption{Noise amplitude, scaling regime, and equilibrium motion. (a) Gaussian probability densities of $q$ at $\kappa=1$ (solid) and $0.6\kappa$ (dashed). The illustrative noise intensities are $D=1$ (weak, left) and $D=4$ (strong, right). Both standard deviations double between panels, leaving the Bhattacharyya overlap $B=\int\sqrt{p_1p_2}\,\dd q=0.984$ unchanged. (b) Rescaled covariance speed $\vS(t_c-t)$ versus distance $\delta$, evaluated from the moments of the nonlinear Fokker--Planck density. Orange: fold. Green: pitchfork. Solid curves: $v=10^{-4}$ with $D=10^{-5},10^{-4},10^{-3}$ (dark to light). Dashed: $v=10^{-3}$ at $D=10^{-5}$. Dotted lines: theoretical prefactors $P=1/(2\sqrt{2})$ and $1/\sqrt{2}$. Fold curves are restricted to $\delta>5D^{2/3}$. (c) Rescaled speeds of the mean (dashed, $v_\mu=|\dot\mu|/\sigma$) and covariance (solid) for a fold at $D=10^{-5}$, $v=10^{-4}$. Gray denotes the estimated non-Gaussian regime $\delta<D^{2/3}$, not a fitted boundary. The vertical axis is logarithmic. Fold moments in (b,c) are conditioned on survival and shown for surviving probability above 0.9999. Distance decreases toward threshold.}
\label{fig:2}
\end{figure}

The cancellation of noise intensity can be seen directly in Fig.~\ref{fig:2}(a). The same fractional reduction in $\kappa$ broadens the Gaussian in each panel. Stronger noise produces wider, lower-peaked distributions but leaves their relative broadening unchanged. The two pairs have the same Bhattacharyya overlap, a measure of similarity equal to unity for identical distributions. A larger absolute change in variance therefore need not convey more information about stability.

This invariance holds within the Gaussian family, not at arbitrarily large noise. We evaluate the Gaussian covariance speed from moments of the time-dependent Fokker--Planck density for the fold and pitchfork. In Fig.~\ref{fig:2}(b), the rescaled speeds approach the predicted plateaus but depart from them near threshold. Stronger noise drives fluctuations into the nonlinear part of the restoring force, while faster driving prevents the distribution from keeping up with the changing equilibrium. The upward deviations for the fold reflect the onset of asymmetric fluctuations. Both noise and driving limit the scaling window~\cite{SM}.

The fold poses a further problem for the total Fisher--Rao speed: its equilibrium moves as $\sqrt{\delta}$. In weak noise this motion is large compared with the fluctuation width, so the mean dominates the statistical speed [Fig.~\ref{fig:2}(c)]. The gray region marks the scale at which fluctuations become comparable to the distance to the saddle and the Gaussian description ceases to be reliable. The curves end before this region. Separating the covariance contribution isolates the universal scaling, while the mean retains information about the mechanism specific to the fold normal form.

\begin{figure}[!t]
\includegraphics[width=\columnwidth]{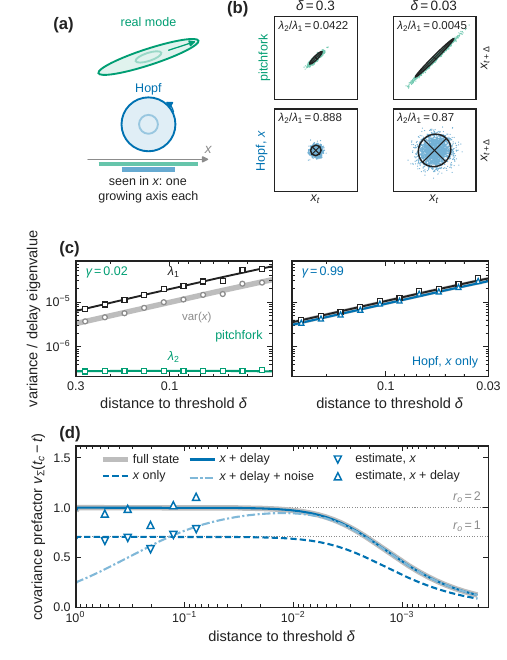}
\caption{Critical directions under partial observation. (a) Schematic fluctuation ellipses far from and near threshold (light and dark). Arrows indicate the softening direction or rotation. Bars show their projections onto $x$. (b) Stationary delay portraits $(x_t,x_{t+\Delta})$ in units of $\sqrt D$, at $\delta=0.3$ and 0.03, with $\Delta=0.3$ (near a quarter Hopf period). Each panel contains 2000 sampled pairs, a two-standard-deviation covariance ellipse, its principal axes (black), and the ratio $\lambda_2/\lambda_1$. Axis limits are shared within each row. (c) Scalar variance (gray, circles) and delay-covariance eigenvalues $\lambda_1$ (black squares) and $\lambda_2$ (green squares or blue triangles) versus $\delta$ for matched ramps ($v=10^{-4}$, $D=10^{-6}$). Lines: linear-noise theory. Symbols: pooled estimates from 60 records per model. The displayed $\gamma$ values are single-record medians. (d) Hopf rescaled covariance speed versus $\delta$ for the full two-component state (thick gray), $x$ alone (dashed), $x$ with a quarter-period delay (solid blue), and the delayed observation with independent measurement noise of variance $3\times10^{-6}$ per coordinate (light dash-dotted). Lines: linear-noise calculations ($v=3\times10^{-6}$, $D=10^{-6}$). Downward and upward triangles: binned single-record estimates for scalar and delayed observations at $v=10^{-5}$, plotted with true $\delta$ and fitted remaining time. Dotted lines mark the $r_o=1,2$ plateaus.}
\label{fig:3}
\end{figure}

\begin{figure*}[!t]
\includegraphics[width=\textwidth]{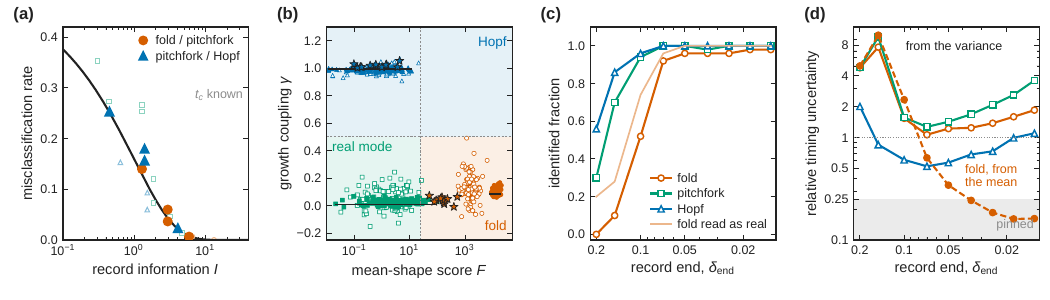}
\caption{Inference from finite records. (a) Misclassification score versus information $I=(\Delta P/2)^2N_{\rm eff}V$, with known $t_c$ and information evaluated from the model decay rate. Black curve: $\Phi(-\sqrt{I})$. Open symbols: individual classes at median information over successful fits. Circles, squares and triangles denote fold, pitchfork and Hopf. Filled circles and triangles: mean errors for fold--pitchfork and pitchfork--Hopf contrasts, at the information corresponding to their mean predicted error. Both information values must be $\geq0.29$ for a pair to be shown. Failed fits count half an error. (b) Growth coupling $\gamma$ versus mean-shape statistic $F$ for scalar records without supplied $t_c$. Open and filled symbols denote ramps at $v=5\times10^{-4}$ and $5\times10^{-5}$ with a near-quarter-period default lag. Horizontal black segments: linear-noise predictions for the slower ramps. Shaded regions and dashed boundaries ($F=25$, $\gamma=1/2$) indicate candidate classes before consistency checks. Stars: 12 voltage records per neuron model (11 fold and one real-mode call for Wang--Buzs\'{a}ki, 12 Hopf calls for Hodgkin--Huxley). (c,d) Same 50 records per normal form ($\delta_0=0.3$, $v=10^{-4}$, $D=10^{-6}$), truncated at the indicated end distance $\delta_{\rm end}$. (c) Fraction with complete class identification (open symbols). Light orange (``fold read as real''): all true folds recognized as real-mode instabilities, including complete fold diagnoses and partial diagnoses without resolved fold character. (d) Median half-width of the $t_c$ profile interval divided by true remaining time. Open symbols: variance-based estimates with true exponents supplied. Filled orange symbols and dashed curve: fold mean-based estimates. The dotted line marks unit relative uncertainty. Gray (``pinned'') marks relative half-width $\leq1/4$. Full pinning additionally requires coverage of true $t_c$ and an interval not censored by the search boundary.}
\label{fig:4}
\end{figure*}

Even where the scaling holds, Eq.~\eqref{eq:clock} contains only the observable critical dimension. A projection onto one variable can conceal the difference between a real mode and a Hopf pair [Fig.~\ref{fig:3}(a)]. With matched decay rates and noise strengths their scalar Gaussian distributions coincide. No instantaneous measure of these distributions can tell the two apart.

The distinction is present in temporal correlations. A Hopf mode rotates in its critical plane, so two observations separated by a suitable lag probe different directions. A real mode does not rotate. In delay coordinates $(x_t,x_{t+\Delta})$~\cite{takens1981,sauer1991}, the pitchfork fluctuations become increasingly elongated as the threshold approaches, whereas the Hopf fluctuations expand in both directions [Fig.~\ref{fig:3}(b)]. Figure~\ref{fig:3}(c) confirms this distinction during a ramp: the scalar variances grow almost identically, but only the Hopf pair exhibits growth of the second delay-covariance eigenvalue. Let $\lambda_1\geq\lambda_2$ be the two delay-covariance eigenvalues. We define their growth coupling as $\gamma=\dd\ln\lambda_2/\dd\ln\lambda_1$. For a lag short compared with the relaxation time, the theory predicts $\gamma\simeq\kappa\Delta/2\to0$ for fold and pitchfork bifurcations, and $\gamma\to1$ for a resolved Hopf pair~\cite{SM}. Comparing the growth of the two directions rather than fitting their time dependence removes the need for $t_c$.

Recovery of the second direction restores the Hopf prefactor. In Fig.~\ref{fig:3}(d), the delayed observation approaches the full-state scaling rather than that of the scalar observation. Estimates from a single ramp show the same distinction. Measurement noise postpones the emergence of the two-direction plateau until the growing fluctuations dominate the noise floor. Near threshold, finite driving destroys the plateau. A recovered critical direction need not yield an accurately measurable prefactor over the available record.

How long must a record be to resolve $P$? Fluctuations are correlated over the relaxation time $1/\kappa$, so densely sampled points are not independent observations. We define the effective number of relaxation times as $N_{\rm eff}=\int_{t_a}^{t_b}\kappa(t)\,\dd t$, where $t_a$ and $t_b$ are the outer boundaries of the windows retained in the fit. Let $V$ be the variance of $\ln\delta$ over this interval, weighted by $\kappa(t)\,\dd t$. It measures the span of softening sampled by the record. To isolate sampling uncertainty, we supply the true threshold time and evaluate $N_{\rm eff}$ and $V$ using the model decay rate. For two candidate prefactors separated by $\Delta P$, the asymptotic misclassification probability is $\Phi(-\sqrt{I})$, where $I=(\Delta P/2)^2N_{\rm eff}V$ and $\Phi$ is the standard normal cumulative distribution~\cite{SM}. The errors for both contrasts collapse approximately onto this prediction when the record contains enough windows [Fig.~\ref{fig:4}(a)]. Resolving the type requires not only many relaxation times but also a measurable change in stability.

An unknown $t_c$ introduces an ambiguity that sampling precision alone does not readily remove: a larger exponent can mimic a nearer threshold. The growth coupling distinguishes one from two softening directions without a time-to-threshold fit. The mean motion can identify a fold independently of the covariance prefactor. To test for fold-like motion, we measure the improvement of a smooth background fit to the mean when a square-root displacement with an adjustable $t_c$ is included. The normalized improvement defines the mean-shape statistic $F$~\cite{SM}.

Figure~\ref{fig:4}(b) shows how the two readouts complement each other: Hopf records cluster near $\gamma=1$, whereas folds stand out through their mean motion. The inference also requires evidence of slowing, a resolved spectral peak for a Hopf, and consistency between mean motion and softening for a fold. If only a single softening real mode can be established, we report a real-mode instability. This is the most specific diagnosis available for pitchfork and transcritical bifurcations and a partial diagnosis for a fold. Records with insufficient evidence remain undecided~\cite{SM}.

To test whether these signatures survive hidden variables and nonlinear feedback, we simulate the Wang--Buzs\'{a}ki and Hodgkin--Huxley neuron models~\cite{wang1996,hodgkin1952}. Their resting states lose stability through a saddle-node on an invariant circle (locally a fold) and a Hopf bifurcation, respectively~\cite{hodgkin1948,rinzel1989,ermentrout1996}. Using only the pre-spike voltage traces, with neither the bifurcation type nor the threshold time supplied, the same readouts identify a fold or its underlying real mode in the former and a Hopf instability in the latter [stars in Fig.~\ref{fig:4}(b)].

Identification of the mechanism and estimation of the threshold time require different amounts of information. We compare the two tasks by progressively extending the same normal-form records [Fig.~\ref{fig:4}(c,d)]. Complete diagnoses become possible while variance-based estimates of the remaining time are still imprecise, even with the correct softening exponents supplied. The light orange curve (``fold read as real'') counts all folds recognized as having a real critical mode, whether or not their fold character has been resolved [Fig.~\ref{fig:4}(c)]. Its earlier rise shows that detecting the critical dimension can be easier than identifying the full class. For a fold, the mean carries stronger timing information than the variance. The mean-based interval eventually enters the shaded precision region in Fig.~\ref{fig:4}(d), where its half-width is at most one quarter of the remaining time.

In the scaling regime, growing fluctuations reflect the low-dimensional structure of the instability~\cite{kuznetsov2004,machta2013}. Their geometry reveals both how rapidly restoring forces weaken and how many directions soften. The missing information in a scalar projection can be recovered from temporal correlations for a resolved Hopf mode. Equilibrium motion provides a different signature of a fold. The two signatures differ in their sensitivity to observation. Mixing and slow background drift can obscure fold motion, while curved backgrounds can imitate it. The oscillatory signature survives many of the tested perturbations~\cite{SM}. Low error under such conditions often comes at the cost of leaving records undecided. Strong noise can eliminate the Gaussian scaling window altogether. The linear fluctuation geometry does not determine the nonlinear saturation of an instability or separate pitchfork from transcritical bifurcations. Noise-induced escape and rate-induced transitions~\cite{ritchie2016} also lie outside the present theory.

For early warning, including physiological monitoring~\cite{chen2012}, the implication is that the mechanism of stability loss may be identifiable well before its timing can be predicted.

\begin{acknowledgments}
\end{acknowledgments}

\bibliography{refs}

\end{document}